%% file: main.tex
\documentclass[conference,letterpaper]{IEEEtran}
\IEEEoverridecommandlockouts
\usepackage{amsmath,amssymb}
\usepackage{booktabs}
\usepackage{cite}
\usepackage{graphicx}
\usepackage{tikz}
\usepackage{xcolor}
\usepackage{array}
\usepackage{url}
\usepackage{microtype}
\usetikzlibrary{arrows.meta,positioning,fit,calc}

\renewcommand{\footnoterule}{\kern-3pt\hrule width 75bp height 0.4bp\kern2.6pt}

\begin{document}

\title{Anatomical Support in Sparse-View X-ray-to-CT Reconstruction: A Controlled Gaussian Splatting Study}

\author{%
\IEEEauthorblockN{%
Dohyun Kweon\textsuperscript{1,2},
Kyeonghun Kim\textsuperscript{2},
Jungwoo Suh\textsuperscript{3},
Daeun Lee\textsuperscript{4},
Minhyuk Kang\textsuperscript{3},
Yoonsu Kim\textsuperscript{3},\\
Taekgyu Lee\textsuperscript{3},
Yului Jeong\textsuperscript{5},
Ken Ying-Kai Liao\textsuperscript{6},
Pa Hong\textsuperscript{7},
Hyuk-Jae Lee\textsuperscript{5},
Nam-Joon Kim\textsuperscript{5,$\dagger$}}
\IEEEauthorblockA{%
\textsuperscript{1}Kyung Hee University, Seoul, Republic of Korea \quad
\textsuperscript{2}OUTTA, Seoul, Republic of Korea \\
\textsuperscript{3}Soongsil University, Seoul, Republic of Korea\quad
\textsuperscript{4}Inje University, Gimhae-si, Republic of Korea\\
\textsuperscript{5}Seoul National University, Seoul, Republic of Korea \quad
\textsuperscript{6}NVIDIA AI Technology Center, Taipei, Taiwan\\
\textsuperscript{7}Samsung Changwon Hospital, Changwon, Republic of Korea\\
\footnotesize
whereami@khu.ac.kr \quad kyeonghun.kim@outta.ai\quad bravoleo@soongsil.ac.kr \quad sara2094@oasis.inje.ac.kr \\ m04199@soongsil.ac.kr \quad  yoonsu1220@soongsil.ac.kr \quad xorrb4798@soongsil.ac.kr \quad yule27@snu.ac.kr \\ kenyingkail@nvidia.com \quad papa.hong@samsung.com \quad hyukjae@snu.ac.kr \quad knj01@snu.ac.kr
}
\thanks{$^\dagger$Corresponding author: knj01@snu.ac.kr}
}

\maketitle

\input{sections/00_abstract_600case}
\begin{figure*}[!t]
  \centering
  \includegraphics[width=0.98\textwidth]{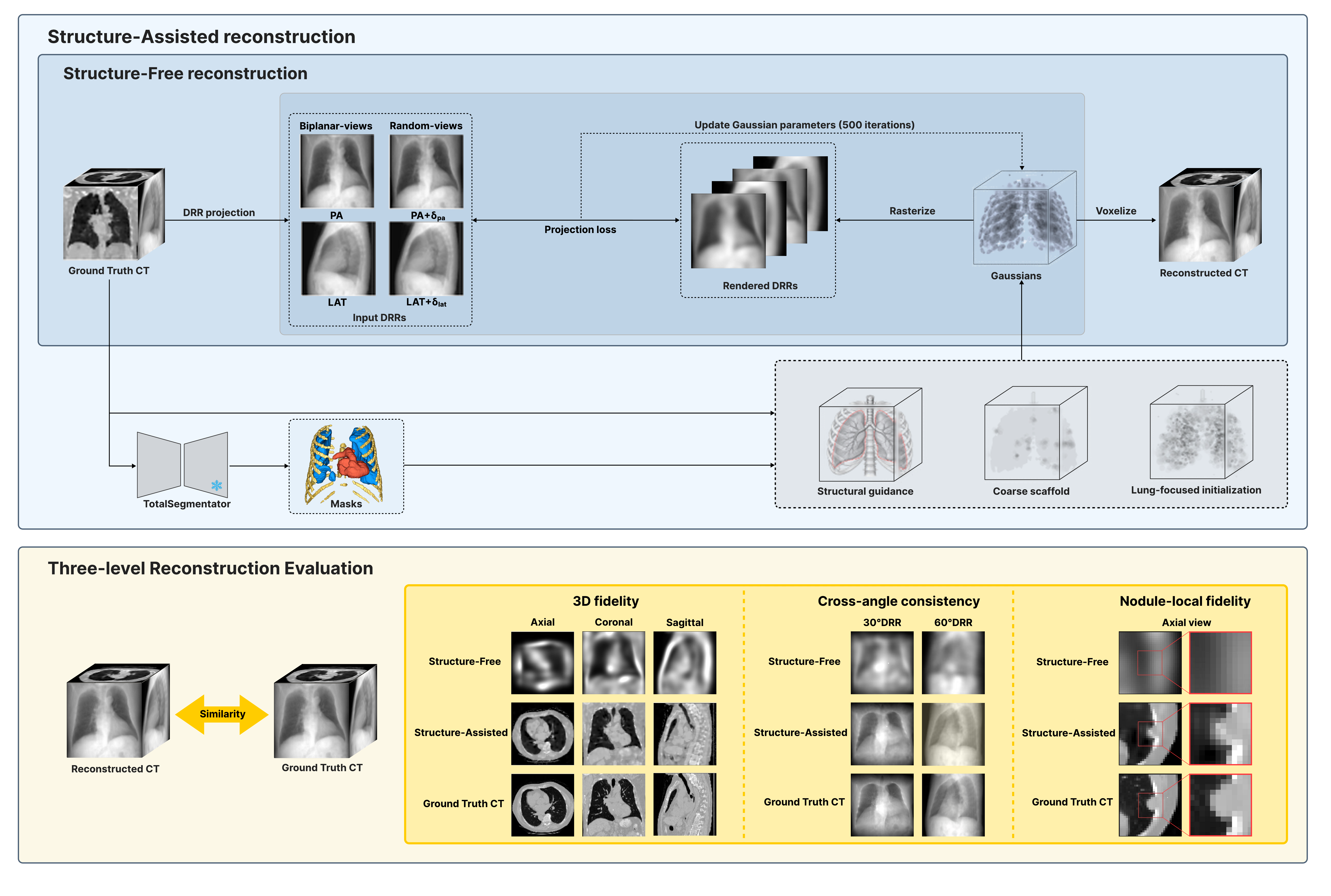}
  \caption{Overview of the controlled comparison between Structure-Free and Structure-Assisted Gaussian reconstruction, evaluated at volumetric, held-out-view, and nodule levels. The rightmost panel shows magnified nodule regions for visual comparison.}
  \label{fig:overview}
\end{figure*}
\input{sections/intro1}
\input{sections/03_method}

\input{sections/04_experiments}
\input{sections/05_results}

\input{sections/07_conclusion}
\input{sections/08_Acknowledgment}
\bibliographystyle{IEEEtran}
\bibliography{references}

\end{document}

%% file: sections/00_abstract_600case.tex
\begin{abstract}
Sparse-view X-ray-to-CT reconstruction is fundamentally underdetermined, and agreement with limited radiographic projections does not guarantee accurate three-dimensional (3D) anatomy. We investigate the combined effect of additional patient-specific anatomical guidance within a controlled Gaussian reconstruction framework. Structure-Free and Structure-Assisted share synthetic posteroanterior (PA) and lateral (LAT) projection targets, a common neighboring-view sampling protocol within $\pm 15^\circ$ using projections generated from the ground-truth CT, and matched Gaussian primitive budgets and optimization schedules. Structure-Assisted additionally uses segmentation labels derived from the ground-truth CT to construct a coarse attenuation scaffold, guide lung-focused initialization, and impose region-specific projection losses. Across 600 LIDC-IDRI CT cases, whole-volume mean absolute error decreases from 0.0845 to 0.0326, while PSNR increases from 18.17 to 25.42 dB. Reprojection errors also decrease at held-out $30^\circ$ and $60^\circ$ viewing angles. Across 1,185 annotated pulmonary nodules, local Pearson correlation increases from 0.454 to 0.819; however, only 27.59\% achieve a contrast-recovery ratio of at least 0.5, with poorer retention among smaller nodules. These findings demonstrate that substantial global reconstruction improvements do not necessarily ensure local nodule preservation. Because the protocol relies on additional information derived from the ground-truth CT, the results do not establish reconstruction performance from acquired radiographs alone.
\end{abstract}


%% file: sections/intro1.tex
\section{Introduction}
Chest radiography is fast, inexpensive, and widely available, whereas computed tomography (CT) provides substantially richer three-dimensional (3D) anatomical information at greater acquisition cost and radiation exposure~\cite{ying2019x2ct,liu2024diffux2ct}. This motivates a long-standing goal in accessible healthcare imaging: recovering useful volumetric information from a small number of radiographic observations~\cite{shen2019patient,kyung2023perspective}. However, sparse-view X-ray-to-CT reconstruction is fundamentally underdetermined. Radiographs integrate attenuation along X-ray paths into two-dimensional projections, allowing different 3D attenuation fields to produce similar radiographic measurements~\cite{van2012regularising}. Thus, projection agreement alone does not guarantee accurate recovery of internal anatomy.

Previous studies have investigated supervised CT reconstruction from one or two radiographic views using adversarial and perspective-projection-based methods~\cite{ying2019x2ct,shen2019patient,kyung2023perspective}. Diffusion-based approaches have also been applied to reconstruction from orthogonal biplanar X-rays~\cite{liu2024diffux2ct,zhang2025dct}. Anatomical information has been incorporated through learned structure priors, structure-aware methods, and projection-derived target priors~\cite{cafaro2023x2vision,cai2024structure,cafaro2024two,cao2025target}. In parallel, neural attenuation fields and self-supervised implicit tomography optimize continuous volumetric representations against projection measurements~\cite{zha2022naf,zang2021intratomo}. Gaussian representations have also been explored for X-ray imaging and sparse-view tomography, including cone-beam CT~\cite{cai2024radiative,NEURIPS2024_4f550cb7,lin2024learning,wu2025discretized}.

Because these approaches differ in architecture and optimization, comparisons across studies cannot directly isolate the combined effect of additional patient-specific anatomical guidance. Moreover, recent work has shown that conventional pixel-wise CT reconstruction metrics may not fully reflect the fidelity of critical anatomical structures~\cite{lin2026pixel}.

We investigate these questions through a controlled paired study of 600 unique patients from the LUNA16-annotated subset of LIDC-IDRI~\cite{armato2011lung,setio2017validation}. Structure-Free and Structure-Assisted share synthetic posteroanterior (PA) and lateral (LAT) projection targets, a stochastic neighboring-view sampling protocol within $\pm15^\circ$, the same base Gaussian initialization with weighting derived from the ground-truth CT (GT CT), a fixed Gaussian primitive budget, and a common optimization schedule. Structure-Assisted additionally uses segmentation-derived anatomical information from the GT CT to construct a coarse attenuation scaffold, guide lung-focused initialization, and impose region-specific projection constraints. This design measures the combined benefit of the additional anatomical components under common reconstruction settings.

We evaluate reconstruction fidelity at complementary scales, including whole-volume accuracy, held-out $30^\circ$ and $60^\circ$ reprojection consistency, major anatomical regions, and 1,185 annotated pulmonary nodules. Together, these evaluations test whether the benefit of anatomical support extends beyond global averages and the projections used during reconstruction. Because both conditions use additional information derived from the GT CT, the results do not establish reconstruction performance from two acquired radiographs alone. A deployable system would need to obtain comparable guidance from clinically available information.

The contributions of this study are threefold:
\begin{itemize}
    \item We provide a paired comparison of Structure-Free and Structure-Assisted Gaussian reconstruction under controlled projection support and common optimization settings across 600 patients.

    \item We evaluate whether anatomical guidance improves whole-volume accuracy and reconstruction fidelity at held-out projection angles and major anatomical regions.

    \item We analyze nodule-local fidelity across 1,185 annotations, identifying a size-dependent limitation in contrast retention despite substantial improvements in global reconstruction metrics.
\end{itemize}

%% file: sections/03_method.tex
\section{Method}

Figure~\ref{fig:overview} illustrates the paired reconstruction framework and evaluation protocol. For each patient, synthetic PA and LAT projections are generated from the GT CT. Structure-Free and Structure-Assisted are optimized separately under a common Gaussian reconstruction framework, while only Structure-Assisted incorporates additional segmentation-derived anatomical guidance. The resulting volumes are evaluated against the GT CT at whole-volume, held-out-view, anatomical-region, and nodule-local levels.

\subsection{Controlled Reconstruction Setting}
The study compares two reconstruction conditions under a common Gaussian optimization framework rather than different model architectures. Synthetic PA and LAT digitally reconstructed radiographs (DRRs) serve as the principal projection targets. At each optimization iteration, two random views, denoted as $\mathrm{PA}+\delta_{\mathrm{PA}}$ and $\mathrm{LAT}+\delta_{\mathrm{LAT}}$ in Fig.~1, are sampled around the PA and LAT directions, respectively. The angular offsets $\delta_{\mathrm{PA}}$ and $\delta_{\mathrm{LAT}}$ are independently drawn from $\mathcal{U}(-15^\circ,15^\circ)$. DRRs generated from the GT CT at these sampled angles serve as auxiliary projection targets. Both conditions follow the same sampling protocol, although the sampled angles are not necessarily identical.

\subsection{Patient-Specific Gaussian Reconstruction}

Both reconstruction conditions use anisotropic Gaussian primitives, each parameterized by a 3D center, anisotropic scale, rotation, and attenuation coefficient \cite{cai2024radiative}. The overlapping primitives define a continuous attenuation field rather than a set of independent voxels.

During optimization, the Gaussian field is rasterized into a dense attenuation volume and projected using a differentiable X-ray operator. The rendered projections are compared with the corresponding target DRRs, and the Gaussian parameters are optimized using the following common objective:

\begin{equation}
\mathcal{L}_{\mathrm{common}}
=
\mathcal{L}_{\mathrm{proj}}
+
\mathcal{L}_{\mathrm{grad}}
+
\mathcal{L}_{\mathrm{MS\text{-}SSIM}}
+
\mathcal{L}_{\mathrm{nbr}}
+
\mathcal{L}_{\mathrm{reg}},
\end{equation}

Here, each term represents its weighted contribution to the objective. $\mathcal{L}_{\mathrm{proj}}$ measures PA/LAT projection agreement, $\mathcal{L}_{\mathrm{grad}}$ enforces projection-gradient consistency, and $\mathcal{L}_{\mathrm{MS\text{-}SSIM}}$ measures multi-scale structural similarity \cite{wang2003multiscale}. The neighboring-view term $\mathcal{L}_{\mathrm{nbr}}$ enforces projection consistency at randomly sampled auxiliary angles, while $\mathcal{L}_{\mathrm{reg}}$ regularizes the Gaussian representation. The loss weights are specified in the implementation details.

Structure-Assisted additionally uses region-specific projection losses, as described in the following subsection. No direct 3D voxelwise reconstruction loss or reprojection loss at the exact $30^\circ$ and $60^\circ$ evaluation angles is used.

\subsection{Matched Conditions and Anatomical Support}

The two conditions differ in whether additional segmentation-derived anatomical guidance is incorporated. Structure-Free does not use anatomical masks, a coarse attenuation scaffold, or region-specific projection losses. Structure-Assisted additionally uses anatomical labels generated from the ground-truth CT using TotalSegmentator~\cite{wasserthal2023totalsegmentator}.

The anatomical information is incorporated in three ways. First, the labels define a coarse attenuation scaffold in which anatomical regions are assigned population-level attenuation values rather than their patient-specific CT intensities. This scaffold provides an additive base volume, while the Gaussian field models residual attenuation.

Second, the lung mask guides Gaussian initialization. Specifically, 65\% of the Gaussian centers are initialized within the lung region, allocating a larger proportion of the fixed Gaussian budget to pulmonary anatomy. Nodule locations are not provided during reconstruction.

Third, the anatomical labels provide a bone mask and its complementary non-bone mask for auxiliary projection constraints. The masked reconstructed and ground-truth CT volumes are projected at the PA and LAT views, and their projections are matched using the same projection loss. These constraints encourage agreement within the corresponding anatomical regions in addition to the global projection objective.

The three components are applied jointly. Therefore, the comparison measures their combined effect rather than the individual contribution of each component.

%% file: sections/04_experiments.tex
\section{Experiments}
\begin{table*}[t]
\centering
\caption{Quantitative reconstruction results on 600 paired patients.}
\label{tab:main}
\small\setlength{\tabcolsep}{5pt}
\begin{tabular}{llrrl}\toprule
Evaluation & Metric & Structure-Free & Structure-Assisted & $\Delta$ (95\% CI)\\\midrule
{Volume} & Volume MAE & 0.0845 & \textbf{0.0326} & $-0.0520\;[-0.0529,-0.0510]$\\
& Volume MSE & 0.0154 & \textbf{0.0029} & $-0.0125\;[-0.0127,-0.0122]$\\
& PSNR (dB) & 18.17 & \textbf{25.42} & $+7.253\;[+7.151,+7.355]$\\
& Central-slice SSIM & 0.749 & \textbf{0.968} & $+0.219\;[+0.215,+0.223]$\\\midrule
{Principal view} & PA MAE & 0.00680 & \textbf{0.00102} & $-0.00577\;[-0.00584,-0.00571]$\\
& LAT MAE & 0.00910 & \textbf{0.00102} & $-0.00809\;[-0.00823,-0.00795]$\\\midrule
{Held-out view} & $30^\circ$ MAE & 0.02462 & \textbf{0.00625} & $-0.01837\;[-0.01871,-0.01805]$\\
& $60^\circ$ MAE & 0.02525 & \textbf{0.00691} & $-0.01834\;[-0.01869,-0.01801]$\\\midrule
{Anatomical region} & Lung MAE & 0.13479 & \textbf{0.04461} & $-0.09018\;[-0.09119,-0.08919]$\\
& Heart MAE & 0.12722 & \textbf{0.03109} & $-0.09613\;[-0.09796,-0.09435]$\\
& Soft-body MAE & 0.11530 & \textbf{0.04306} & $-0.07224\;[-0.07324,-0.07127]$\\\bottomrule
\end{tabular}
\end{table*}

\begin{figure*}[t]
\centering
\includegraphics[width=0.90\textwidth]{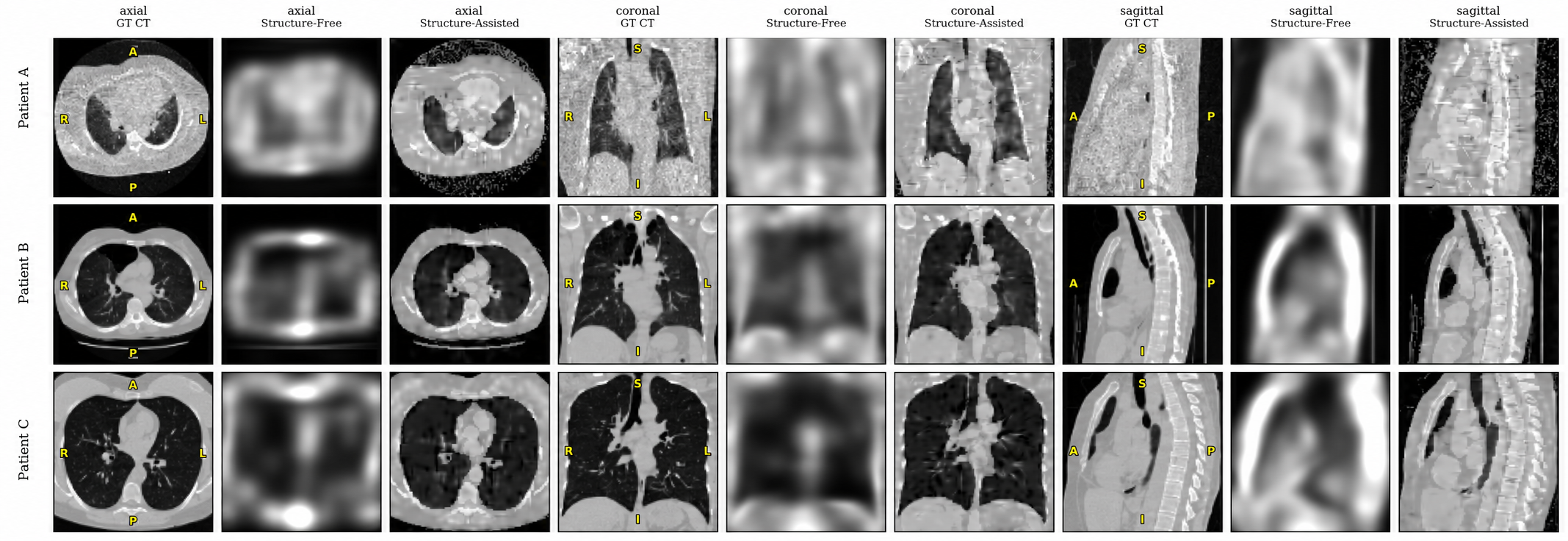}
\caption{Representative multiplanar CT reconstructions.}
\label{fig:qualitative}
\end{figure*}
\subsection{Dataset and Implementation Details}

The primary study comprises 600 unique patients from the
LUNA16-annotated subset of LIDC-IDRI~\cite{armato2011lung,setio2017validation},
with one CT series per patient and fully paired Structure-Free and
Structure-Assisted reconstructions. Each volume is resampled to a
$128^3$ cubic grid and reconstructed at $96^3$. The lesion-local
evaluation includes 1,185 annotated nodules in 599 patients within the
same cohort. CT intensities were clipped to [-1000, 1000] HU and linearly normalized to [0, 1] before volumetric resampling and reconstruction.


Each reconstruction uses 32,768 anisotropic Gaussian primitives and is optimized for 500 iterations with a learning rate of 0.005. In the common objective of Eq.~(1), the projection-gradient, MS-SSIM, and neighboring-view loss weights are 0.1, 0.2, and 1.0, respectively. The density-L1 and scale-L2 regularization weights are $5\times10^{-4}$ and $5\times10^{-3}$, respectively. Structure-Assisted additionally uses region-specific projection losses for bone and non-bone regions. The auxiliary loss has an overall weight of 0.5, with the non-bone term weighted by 0.25 relative to the bone term, yielding effective weights of 0.5 and 0.125, respectively. Both conditions share the same Gaussian primitive budget, base initialization strategy, and stochastic neighboring-view sampling protocol.

\subsection{Evaluation Protocol}

The evaluation is designed to test reconstruction fidelity at
complementary spatial and geometric scales rather than relying on a
single global image metric.

\textbf{Volumetric fidelity.}
Whole-volume MAE and mean squared error (MSE) directly measure voxelwise
agreement with the paired GT CT, while PSNR and central-axial-slice
SSIM~\cite{wang2004image} provide complementary intensity- and structure-sensitive measures.
These endpoints test whether anatomical support improves the reconstructed
3D attenuation field globally.

\textbf{Projection and held-out geometric consistency.}
Projection MAE is first measured at the principal PA and LAT views.
We then reproject the completed reconstructed volume at exact
$30^{\circ}$ and $60^{\circ}$ viewing angles and compare these
projections with DRRs rendered from the paired GT CT at the same
angles. Because these exact views are excluded from optimization, they
test whether improvement persists beyond the principal supported
geometry rather than only at the projections used during reconstruction.
This evaluation provides cross-angle consistency evidence but does not
establish uniqueness of the reconstructed 3D solution.

\textbf{Anatomical-region fidelity.}
Volume MAE is additionally measured within TotalSegmentator-defined lung,
heart, and soft-body regions. These endpoints test whether improvement
in the global volume is also observed within major thoracic anatomical
compartments rather than being driven primarily by background or
large-volume averaging.

\textbf{Nodule-local fidelity.}
At each known LUNA16 annotation location, the annotated center and
diameter are mapped into the reconstruction grid and define a common
local 3D patch in the GT CT and reconstructed volumes. Nodule MAE measures local reconstruction error, while the local Pearson correlation coefficient ($r$) measures similarity between the GT CT and reconstructed CT attenuation patterns within the corresponding 3D patch. We define
nodule-to-shell contrast as

\begin{equation}
C=\mu_{\mathrm{nodule}}-\mu_{\mathrm{shell}}, \qquad
CR=\frac{C_{\mathrm{recon}}}{\max(|C_{\mathrm{GT}}|,10^{-8})},
\end{equation}

where $C_{\mathrm{GT}}$ and $C_{\mathrm{recon}}$ denote the nodule-to-shell contrast measured in the GT CT and reconstructed CT, respectively. The surrounding shell extends two reconstruction voxels beyond the annotation-derived ellipsoid. We report the percentage of annotations satisfying $\mathrm{CR} \geq 0.5$, indicating a reconstructed nodule-to-shell contrast of at least 50\% of the GT CT contrast magnitude.
Annotation locations are used only for post-reconstruction evaluation; this endpoint is not
lesion detection or diagnostic sensitivity. Results are stratified by
nodule diameter because local fidelity is sensitive to the finite
spatial resolution of the $96^3$ reconstruction.

\begin{table*}[!t]
\centering
\caption{Nodule-level reconstruction fidelity.}
\label{tab:nodule}
\small\setlength{\tabcolsep}{5pt}
\begin{tabular}{llrrrl}\toprule
Subset & Metric & $n$ & Structure-Free & Structure-Assisted & $\Delta$ (95\% CI)\\\midrule
{All} & Nodule MAE & 1,185 & 0.1280 & \textbf{0.0759} & $-0.0521\;[-0.0559,-0.0484]$\\
& Local Pearson correlation & 1,185 & 0.454 & \textbf{0.819} & $+0.365\;[+0.351,+0.378]$\\
& $CR\geq0.5$ (\%) & 1,185 & 1.27 & \textbf{27.59} & $+26.33$ pp $[+23.63,+29.03]$\\\midrule
{$\geq10$ mm} & Nodule MAE & 280 & 0.1595 & \textbf{0.0979} & $-0.0616\;[-0.0700,-0.0533]$\\
& Local Pearson correlation & 280 & 0.410 & \textbf{0.834} & $+0.424\;[+0.398,+0.451]$\\
& $CR\geq0.5$ (\%) & 280 & 0.36 & \textbf{63.93} & $+63.57$ pp $[+57.86,+69.29]$\\\midrule
{$\geq15$ mm} & Nodule MAE & 127 & 0.1705 & \textbf{0.0946} & $-0.0760\;[-0.0883,-0.0642]$\\
& Local Pearson correlation & 127 & 0.419 & \textbf{0.860} & $+0.441\;[+0.405,+0.479]$\\
& $CR\geq0.5$ (\%) & 127 & 0.00 & \textbf{79.53} & $+79.53$ pp $[+72.44,+86.61]$\\\bottomrule
\end{tabular}
\end{table*}

\subsection{Statistical Analysis}
All comparisons are paired at the patient or matched-nodule level across
the two reconstruction conditions. For each endpoint, the paired difference
is defined as
\begin{equation}
\Delta =
\mathrm{Structure\text{-}Assisted}
-
\mathrm{Structure\text{-}Free}.
\end{equation}
All tabulated values are cohort-level or lesion-subset means. We report
the mean paired difference, the number of paired samples favoring
Structure-Assisted, and two-sided 95\% bootstrap confidence intervals
for $\Delta$. Case-level endpoints use 10,000 paired bootstrap resamples
over patients,
whereas nodule-local endpoints use 10,000 bootstrap resamples over matched
annotations. In Table~\ref{tab:nodule}, diameter subsets are cumulative and
pp denotes percentage points. The nodule-local intervals are interpreted as lesion-level
descriptive intervals rather than patient-level diagnostic inference. No null-hypothesis
significance testing is used as the primary basis for interpretation.

%% file: sections/05_results.tex
\section{Results}
\subsection{Global and Anatomical-Region Fidelity}
Structure-Assisted improved whole-volume reconstruction accuracy across the 600 paired cases (Table~\ref{tab:main}). Volume MAE decreased from 0.0845 to 0.0326 (61.5\% reduction; paired $\Delta=-0.0520$, 95\% CI $[-0.0529,-0.0510]$), while PSNR increased from 18.17 to 25.42~dB and central-slice SSIM from 0.749 to 0.968. Improvements across error- and similarity-based metrics indicate that the gains are not limited to a single measure.

Region-specific MAE decreased by 66.9\%, 75.6\%, and 62.7\% in the lung, heart, and soft-body regions, respectively. Structure-Assisted achieved lower MAE in all three regions for every paired case, showing that the whole-volume improvement also extends to major anatomical structures.

Figure~\ref{fig:qualitative} shows representative multiplanar reconstructions. Patients A--C were selected to span smaller, median, and larger paired volume-MAE improvements, rather than to show only the best-performing cases. Compared with Structure-Free, Structure-Assisted more clearly recovers major thoracic anatomical structures across axial, coronal, and sagittal views.

\subsection{Held-Out Projection Consistency}
Structure-Assisted reduced projection MAE at both principal views (Table~\ref{tab:main}). Improvements also extended to the held-out $30^\circ$ and $60^\circ$ views, where MAE decreased from 0.02462 to 0.00625 (74.6\%) and from 0.02525 to 0.00691 (72.7\%), respectively. Both held-out errors decreased in all 600 paired cases.

These results were obtained by reprojecting the completed volumes without optimization at the evaluation angles. They demonstrate improved fidelity at unoptimized viewing angles within the controlled GT-CT-derived projection setting, but do not establish reconstruction performance from two acquired radiographs alone.

\subsection{Nodule-Local Fidelity}
Despite the substantial improvements in global reconstruction accuracy, nodule-local measurements revealed remaining limitations (Table~\ref{tab:nodule}). Across 1,185 annotated nodules, nodule MAE decreased from 0.1280 to 0.0759 ($\Delta=-0.0521$, 95\% CI $[-0.0559,-0.0484]$) and local Pearson correlation increased from 0.454 to 0.819 ($\Delta=+0.365$, 95\% CI $[+0.351,+0.378]$). Structure-Assisted achieved higher local correlation for 1,177 of the 1,185 nodules. 

However, the proportion of nodules meeting the contrast-recovery threshold of CR $\geq$ 0.5 increased from only 1.27\% to 27.59\%. For nodules at least 10 mm in diameter (n = 280), this proportion increased from 0.36\% to 63.93\%, while local correlation increased from 0.410 to 0.834. Among nodules at least 15 mm (n = 127), the corresponding values increased from 0\% to 79.53\% and from 0.419 to 0.860, respectively. 

Fig. 3 illustrates these cumulative diameter-threshold results.These findings show that improvements in global and local image similarity do not necessarily translate into adequate nodule contrast retention, particularly for smaller nodules. Limited reconstruction resolution may contribute to this size dependence, although its individual contribution has not been established. Because known annotation locations are used for evaluation, these results characterize local reconstruction fidelity rather than lesion detection or diagnostic performance.
\begin{figure}[!t]
\centering
\includegraphics[width=0.85\columnwidth]{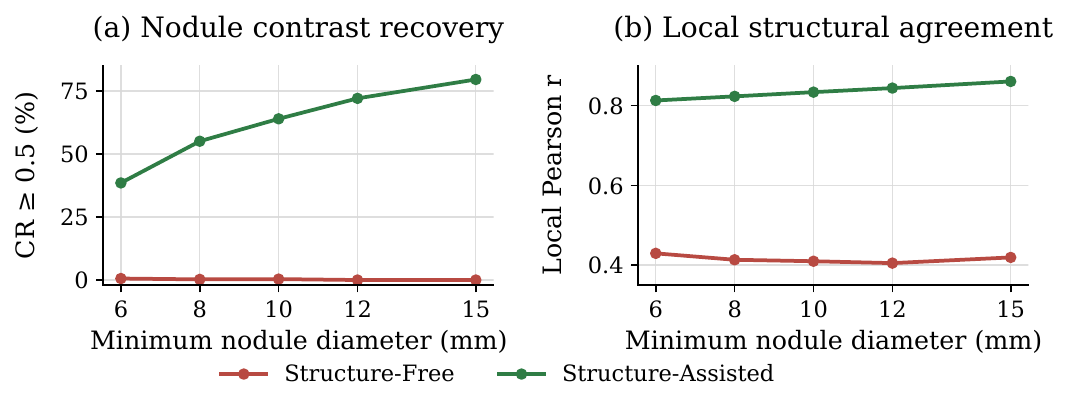}
\caption{Nodule contrast retention and local Pearson correlation across minimum diameter thresholds.}
\label{fig:nodule-size}
\end{figure}

%% file: sections/07_conclusion.tex
\section{Conclusion}
Explicit segmentation-derived anatomical guidance substantially improved reconstruction fidelity under a controlled Gaussian reconstruction protocol. Across 600 paired cases, Structure-Assisted reduced whole-volume MAE by 61.5\% and increased PSNR by 7.25 dB, with improvements extending to held-out views and major anatomical regions. However, despite higher local similarity across 1,185 annotated nodules, only 27.59\% met the contrast-recovery threshold of 0.5, with poorer retention among smaller nodules. These findings emphasize the need to evaluate local anatomical preservation alongside global reconstruction metrics when developing reliable reconstruction methods for accessible healthcare imaging. Because the study relies on privileged GT-CT-derived support, the results do not establish clinical performance or reconstruction from acquired radiographs alone.

%% file: sections/08_Acknowledgment.tex
\section{Acknowledgment}
This work was supported by IITP grants funded by MSIT (IITP-2023-RS-2023-00256081 and RS-2026-25549926) and the ANCHOR Program funded by MOE and the Seoul Metropolitan Government (2026-ANCHOR-01-110), Republic of Korea.